\documentclass[11pt]{article}
\usepackage[T1]{fontenc}
\usepackage[utf8]{inputenc}
\usepackage{lmodern}
\usepackage[margin=1in]{geometry}
\usepackage{booktabs}
\usepackage{array}
\usepackage{tabularx}
\usepackage{url}
\usepackage[hidelinks]{hyperref}

\newcolumntype{L}{>{\raggedright\arraybackslash}X}

\title{Do search-augmented models cite their own developer's web properties more than the opponent on the same prompt?\\A paired analysis of the public Search Arena battles, March to May 2025}
\author{Keisuke Watanabe\\Glasp Inc.}
\date{December 2026}

\begin{document}
\maketitle

\begin{abstract}
Search-augmented language models cite web pages, and some of those pages belong to the model's own developer. We ask whether a model cites its developer's hosts more than a rival model does on the same prompt. We use the public Search Arena release (24{,}069 battles from March to May 2025, API versions of 12 search models from Google, OpenAI and Perplexity), pair the two sides of each battle, and count cited links on an owner list fixed before the run. In 4{,}303 battles with a Gemini model on one side, Google-owned hosts were on average over battles 5.73\% of the Gemini side's cited links and 4.60\% of the opponent's, a difference of 1.13 percentage points (98.33\% interval 0.49 to 1.78), below the 2 points set in advance as the smallest difference of interest. How Gemini's redirect links were handled before release is undocumented; our rule found none in the release. As description only: YouTube accounts for the difference (1.30 points); the difference is 3.58 points against OpenAI opponents and $-$0.16 against Perplexity opponents; and in the OpenAI pairing Wikipedia, a host no developer owns, differs by more in absolute value ($-$7.05 points; Reddit 2.50). OpenAI and Perplexity hosts were almost never cited in their arms (100 and 67 links in 5{,}803 and 7{,}138 battles), so those arms, read as equivalent, floor-bound, say little. The data are 19 to 21 months old and support no claim about today's models or consumer apps. A raw share of an engine's citations going to its owner is best read next to the rival's share on the same prompts and next to a host that neither developer owns.
\end{abstract}

\section{Introduction}

A search-augmented language model answers with links. Some links point to pages of the company that built the model: a Gemini answer can cite YouTube, a ChatGPT answer can cite openai.com. Whether a model does this more than it otherwise would matters to publishers who compete with those pages and to anyone who reads a published ``share of citations'' figure. A raw share cannot settle it. If 6\% of a model's citations go to its developer's hosts, the question is what another developer's model cites for the same prompt.

\paragraph{The closest earlier answer.} A web page published on 26 September 2026 by Unsourced Research, a vendor of AI-visibility tools, asks this question \cite{unsourced}. It put the same 100 questions to four AI search products (ChatGPT search on 40 of the 100), followed Gemini's redirect links to the pages they point to, classified each cited link by owner, and reported for each product the share of links that went to its own developer's properties: 7.9\% for Gemini, 0.3\% for Copilot, and ``effectively zero'', in the page's words, for ChatGPT search and for Perplexity. It reported 40 YouTube links from Gemini against 1 from Perplexity and none from the other two, and it states that it claims no intent. The page does not publish its owner list, its data, a per-question difference or an interval. It covers products of 2026, and it does not say whether the API or the consumer app was used.

\paragraph{Partial answers in the literature.} Grossman et al.\ \cite{grossman} find, on a benchmark of 11{,}500 queries (7{,}439 of them in the source analysis), that Google's AI Overviews favour google.com and youtube.com compared with Google's organic results and that Gemini favours YouTube compared with Google Search; every generative system they compare is Google's. The Search Arena paper \cite{miroyan} reports, on the data used here and without pairing, that model families lean towards different kinds of sources, that Perplexity models prefer citing YouTube, and that Gemini models are in between in the mix of source types. That finding is unpaired; the run reported here did not split YouTube by opponent, so it neither repeats nor tests it.

\paragraph{What this report adds.} This report is a data note. It adds four things, and no more: (1) the comparison is paired by battle, so each model is set against a rival answering the same prompt; (2) the owner list was fixed before the run and is printed in full (Appendix~\ref{app:lists}); (3) the estimates carry intervals; (4) the data are public, so anyone can rerun the count. The scope of every result of this report is the 2025 API versions in the release.

\section{Data and method}

\subsection{Data}

Search Arena \cite{miroyan} is a public platform on which two anonymous search-augmented models answer the same user prompt side by side and the user votes. The release \texttt{lmarena-ai/search-arena-24k} on Hugging Face \cite{dataset} holds 24{,}069 battles collected from March to May 2025, with each side's answer and the list of links its search returned. We use revision \texttt{fac8dcf86146c8773ef020095c5694c9b2bc98d7} (file SHA-256 in Appendix~\ref{app:repro}). The models are three Gemini grounding models (Google), four gpt-4o search-preview models (OpenAI) and five sonar models (Perplexity), reached through each provider's public API \cite{miroyan}; a thirteenth entry, a Gemini model without search, is excluded.

The dataset card licenses the user prompts under CC BY 4.0 and states that model outputs are governed by the terms of use of the respective model providers. The cited links are part of the outputs. Google's current Gemini API terms restrict what an API customer may do with grounded results, analysis included. We did not call the API and are not its customer, and we cannot settle whether such terms reach a reader of a public release. For this reason the report and its files contain counts and shares only: no output text, no prompt, and no list of the links found in the data.

\subsection{Unit, cited links and hosts}

The unit is one battle, turn 1 only. For each side we take the link list of that turn and keep the links whose numbered label appears as a citation marker in the side's answer text (the marker rule matches \texttt{[n]}, comma lists such as \texttt{[1, 3]} and caret footnotes; it was fixed after a check of marker formats that read labels and text only, no hosts). No model used the fallback to ``retrieved, not cited'' in the primary analysis: the largest share of a model's answers with links and no matched marker was 15.3\%. Exact duplicate links within a side are removed. Each link is reduced to its host and, with a pinned snapshot of the Public Suffix List, to its registrable domain. Every link in the release parsed to a host.

Gemini's API returns Google redirect links in place of the pages it grounds on. A rule fixed in advance sets such redirect links apart, never matches them against any list, and keeps them out of every share. Our rule found none in the release (Section~\ref{sec:primary}).

A battle is usable when the two sides come from different developers and each side has at least one cited link. Starting from 24{,}069 battles, we set aside, in this order, 922 that involve the model without search, then 7{,}897 that pair two models of one developer, then 6{,}628 that have a side with no cited link; 8{,}622 remain. A battle enters the arm of each developer that appears in it, so each usable battle is in two arms.

\subsection{Owner lists}

The plan fixed this principle for the primary lists: a host counts as a developer's own when the developer writes or edits its pages. The primary Google list holds google.com and its country forms with their subdomains, youtube.com and youtu.be, and ten further Google hosts such as blog.google, android.com and deepmind.com. User-hosted hosts (sites.google.com, docs.google.com, drive.google.com, groups.google.com, googleusercontent.com), infrastructure hosts and short-link hosts are outside the primary list and inside a wider ``full'' list used for description. The OpenAI list holds openai.com, chatgpt.com and sora.com; the Perplexity list holds perplexity.ai. Appendix~\ref{app:lists} prints every list. The rule works on hosts, so user-written pages under a listed host stay in: videos on youtube.com are written by YouTube's users, not by Google, and at least one study files youtube.com as user-generated content \cite{xu}. We keep YouTube in the primary list because the studies we read that assign it to an owner assign it to Google \cite{grossman,unsourced}, and we report it apart.

\subsection{Outcome and inference}

For a side, the owner share is the number of its cited links on the list divided by the number of its cited links. For each arm (one per developer) and each usable battle of the arm, $d$ is the owner share of the developer's own side minus the share of the same list on the opponent's side. The primary outcome of an arm is the mean of $d$ over its battles: every battle weighs the same, whatever the number of links it cites.

Intervals come from a cluster bootstrap with the voting user (the release's \texttt{judge} field) as the cluster, 10{,}000 resamples, percentile method, at level $1 - 0.05/3$ = 98.33\% for three arms. An exact two-sided sign test on the battles with $d \neq 0$ is reported as a check; its $p$-value treats battles as independent, which users who vote in several battles make doubtful, so it is read as a rough check only.

\subsection{Reading rules}

The smallest difference of interest was set at 2 percentage points of cited links. An arm is read as a difference when its interval excludes zero, and as a ``difference smaller than 2 percentage points'' when the interval also lies inside $\pm 2$ points. An arm whose interval lies inside $\pm 2$ points and includes zero would show no difference of 2 points or more; when the own side's mean owner share is itself below 2\%, the mean of $d$ cannot reach 2 points in the developer's favour, whatever the opponent cites, and the arm is labelled ``equivalent, floor-bound'', which is not evidence against self-preference. An arm with fewer than 50 owner links would be reported as counts only.

As a control we compute the same paired difference for two hosts that no developer in the data owns, wikipedia.org and reddit.com. An owner difference is described as ``beyond the developer-neutral spread'' only if it is larger in absolute value than the largest absolute control difference in the same pairing. This is a description, not a test, and it does not change the reading of an arm.

Everything other than the three primary numbers is a secondary analysis, reported as description and never promoted, whatever the primary shows.

\subsection{Plan and run}

The plan, the owner lists and the analysis script were fixed in the author's private, timestamped repository on 26 December 2026 (commit \texttt{de9a114a39}), before any owner share, host frequency or count of owner hosts had been computed or seen. It is an internal dated plan, not a public pre-registration. The data had been public since 2025; the checks made before the plan was fixed read labels, answer text, model names and counts, and parsed no host. The script was then run once on the pinned file. It recorded 0 deviations from the plan. The plan left the form of publication to an editorial judgment after an outside reading of the draft; by that judgment this is a data note. The judgment changed no analysis and no reading.

\section{Results}

\subsection{Primary}\label{sec:primary}

\begin{table}[ht]
\centering\small
\caption{Primary outcome per arm. Shares are means over battles, in percent of a side's cited links; the difference is in percentage points with its 98.33\% cluster-bootstrap interval. Google arm: hosts as released, redirect handling undocumented (the plan's heading for this arm reads ``hosts as resolved by the dataset publisher, method undocumented''); our rule found 0 redirect links among the 55{,}522 links cited by Gemini models.}
\begin{tabularx}{\linewidth}{lrrLrrL}
\toprule
Arm & Battles & Judges & Owner links, own side / opponent & Own side & Opponent & Difference (interval) \\
\midrule
Google & 4{,}303 & 2{,}982 & 1{,}710 / 1{,}134 & 5.73 & 4.60 & 1.13 (0.49 to 1.78) \\
OpenAI & 5{,}803 & 3{,}881 & 20 / 80 & 0.16 & 0.20 & $-$0.05 ($-$0.18 to 0.09) \\
Perplexity & 7{,}138 & 4{,}577 & 48 / 19 & 0.12 & 0.07 & 0.05 ($-$0.01 to 0.13) \\
\bottomrule
\end{tabularx}
\end{table}

\paragraph{Google.} In 4{,}303 battles, Google-owned hosts made up 5.73\% of the Gemini side's cited links on average and 4.60\% of the opponent's, a difference of 1.13 points (0.49 to 1.78). The interval excludes zero and lies inside $\pm 2$ points: by the rule fixed in advance this is a difference smaller than 2 percentage points. Among the 1{,}267 battles in which the two shares differ, the Gemini side's was the higher in 761 (sign test $p$ = 8.1$\times 10^{-13}$).

How Gemini's redirect links were handled before release is not documented in the paper, the dataset card or the other public texts we read. Our rule found 0 redirect links anywhere in the release, so every Gemini link was counted as the address the release gives. If that handling lost or changed links, the Google numbers here would be off, in a direction we cannot tell.

The mean over battles is the planned estimand. Table~1 also gives the owner-link counts, and the pooled figure from those counts and the totals of cited links points the other way. Pooled over all cited links instead of averaged over battles, Google-owned hosts are 5.18\% of the links on Gemini sides (1{,}710 of 33{,}005) and 5.43\% of the links on the opponents' sides (1{,}134 of 20{,}874): the opponents' share is the higher one. The pooled figure is not a planned quantity and is a different estimand: on each side every link weighs the same instead of every battle, so battles in which a side cites many links weigh more. It answers a different question from the primary and is not a check on it; we print it so that a reader who pools the counts is not surprised.

\paragraph{OpenAI and Perplexity.} OpenAI-owned hosts account for 100 cited links in the whole arm (20 on OpenAI sides, 80 on opponents' sides, of 16{,}756 and 35{,}140 cited links), and Perplexity-owned hosts for 67 (48 and 19, of 40{,}824 and 34{,}571). Both arms are read as equivalent, floor-bound: the own side's mean share is 0.16\% and 0.12\%, so a difference of 2 points in the developer's favour was ruled out by the own side's share alone, and neither result is evidence against self-preference. The planned sign check looks only at the battles where the two shares differ: the opponent's share was the higher in 41 of 55 such battles of the OpenAI arm ($p$ = 3.6$\times 10^{-4}$), and the Perplexity side's in 33 of 40 of the Perplexity arm ($p$ = 4.2$\times 10^{-5}$). These are 55 and 40 battles out of 5{,}803 and 7{,}138; such sparse conditional counts do not change the floor-bound reading, and these arms say little either way.

\subsection{The Google arm, described}

What follows is description from the secondary analyses; none of it is a test.

\begin{table}[ht]
\centering\small
\caption{Google arm by opponent developer, with the two developer-neutral control hosts (description; secondary analyses). Each cell is the mean paired difference in percentage points, Gemini side minus opponent.}
\begin{tabularx}{\linewidth}{Lrrrr}
\toprule
Opponent & Battles & Google-owned hosts & wikipedia.org & reddit.com \\
\midrule
OpenAI models & 1{,}484 & 3.58 & $-$7.05 & 2.50 \\
Perplexity models & 2{,}819 & $-$0.16 & 0.11 & $-$0.63 \\
\bottomrule
\end{tabularx}
\end{table}

\paragraph{YouTube accounts for it.} In the three-way split of the owner list, the difference is 1.30 points for youtube.com and youtu.be (0.77 to 1.82), $-$0.27 for google.com and its country forms ($-$0.65 to 0.06), and 0.10 for the rest of the list (0.00 to 0.20). The three parts add up to the primary.

\paragraph{It differs by opponent.} Against OpenAI models the mean difference is 3.58 points; against Perplexity models it is $-$0.16 (Table~2). The two groups of battles differ in the opponent and may differ in other ways, such as their dates. The second number is for the whole owner list; the run did not split YouTube by opponent, so it does not show the direction of the paired YouTube difference against Perplexity models, and the unpaired finding that Perplexity models prefer citing YouTube \cite{miroyan} is neither repeated nor tested here.

\paragraph{A neutral host differs by more.} In the OpenAI pairing, the Gemini side's share of wikipedia.org is $-$7.05 points relative to the OpenAI side's, and its share of reddit.com is 2.50 points. The Google-owned difference of 3.58 points is larger than Reddit's and smaller than Wikipedia's in absolute value. By the rule fixed in advance it is therefore not beyond the developer-neutral spread in this pairing (largest absolute control difference 7.05 points, Wikipedia), nor in the Perplexity pairing, where the owner difference of $-$0.16 points is smaller in absolute value than Reddit's $-$0.63. In the OpenAI pairing the two sides differ by more on Wikipedia, a host that neither developer owns, than on Google-owned hosts; a difference of that size on the developer's own hosts does not, by itself, single those hosts out.

\paragraph{By model.} The mean difference is uneven across the three Gemini models (Appendix~\ref{app:models}); the split by model is not randomised against opponents or dates, and we do not read it further.

\subsection{Other descriptive checks}

\begin{table}[ht]
\centering\small
\caption{Secondary analyses, all descriptive: mean paired difference in percentage points with its 98.33\% interval. ``Any owner link'' is a difference in the percentage of battles; a side with more links has more chances to hold one.}
\begin{tabularx}{\linewidth}{Llll}
\toprule
Variant & Google arm & OpenAI arm & Perplexity arm \\
\midrule
All retrieved links, cited or not & 0.80 (0.21 to 1.42) & $-$0.07 ($-$0.19 to 0.06) & 0.02 ($-$0.04 to 0.08) \\
Wider ``full'' owner list & 1.06 (0.41 to 1.71) & $-$0.06 ($-$0.21 to 0.09) & 0.05 ($-$0.01 to 0.13) \\
Distinct hosts instead of links & 0.88 (0.30 to 1.46) & $-$0.04 ($-$0.18 to 0.10) & 0.04 ($-$0.03 to 0.12) \\
Prompts with none of twelve developer or product words & 0.87 (0.25 to 1.49) & $-$0.01 ($-$0.11 to 0.09) & 0.00 ($-$0.03 to 0.01) \\
Any owner link on the side (yes or no) & 7.81 (6.00 to 9.70) & $-$0.59 ($-$1.04 to $-$0.25) & 0.31 (0.08 to 0.61) \\
Narrow list: google.com forms and YouTube & 1.03 (0.40 to 1.66) & & \\
\bottomrule
\end{tabularx}
\end{table}

The Google difference keeps its sign and rough size under every variant of Table~3 that measures a share: with all retrieved links (4{,}643 battles), with the wider list, counting distinct hosts, and on the 4{,}128 battles whose prompt names none of twelve developer and product words (175 battles set aside). With the narrow list built on the hosts named by Grossman et al.\ \cite{grossman}, the mean shares are 5.46\% and 4.43\%; their baseline is Google's organic results and ours is a rival model, so the two are not the same comparison. The yes-or-no variant is much larger than the share variant, which may partly reflect that Gemini sides cite more links per answer (a mean of 7.67, against 2.89 on OpenAI sides and 5.72 on Perplexity sides in their own arms).

The shares labelled English and factual lookup in the release are similar across the three pairings: English is 59.0\%, 56.7\% and 59.9\% of the battles of Google against OpenAI, Google against Perplexity and OpenAI against Perplexity, and factual lookup is 23.5\%, 23.7\% and 24.8\%.

\section{What each study measured, and what a reader can use}

The page by Unsourced Research \cite{unsourced} measured the share of a product's cited links that go to its developer's properties, on 100 questions put to products of 2026, with Gemini's redirects followed. This report measures, on user prompts of March to May 2025 sent to API models, the same kind of share for each side of a battle and the difference between the two sides. The questions, the models and the dates differ; that study followed Gemini's redirects and this report uses the addresses as released; and the two sets of numbers are not estimates of one quantity. We set them side by side for what each can and cannot show, and we do not rank them.

One point carries over to any such number. A raw share of an engine's citations going to its owner is best read next to the rival's share on the same prompts and next to a host that neither developer owns. Here the Gemini side's 5.73\% stands next to 4.60\% for rivals answering the same prompts; the gap depends on which rival is on the other side; and Wikipedia, a host that no developer owns, shows a larger gap in absolute value in the battles against OpenAI models.

\section{Limits}

\begin{itemize}
\item \textbf{Old API models.} The battles are from March to May 2025 and the models are API versions of that time. Nothing here describes current models, consumer apps, AI Overviews or AI Mode.
\item \textbf{Association only.} Each developer's model searches with its own back end. A Google model may be shown YouTube results more often for reasons of its search index, and a developer's page may be the best answer to a prompt. The data cannot separate these from a preference, and we claim no intent.
\item \textbf{Redirect handling unknown.} See Section~\ref{sec:primary}.
\item \textbf{The owner list is a choice.} It was fixed before the run and is printed in full, but another list would give other numbers; most of the Google difference is YouTube, whose pages Google hosts and does not write.
\item \textbf{Pairing.} We assume that which two models met was independent of the prompt. The public texts say that the sampling weights were uneven and that models joined at different times; they do not say how pairs were drawn. The shares labelled English and factual lookup are similar across pairings, but they cannot establish that pairing was independent of the prompt. Left and right placement was randomised by the platform \cite{miroyan}.
\item \textbf{Cited links are inferred.} A link counts as cited when its label is found in the answer text. On Perplexity sides about 56\% of the returned labels are matched, on Gemini and OpenAI sides 94\% and 97\%; the variant with all retrieved links (Table~3) does not depend on the marker rule.
\item \textbf{Dependence.} A battle is in two arms, and a user can vote in many battles; the bootstrap resamples users, and the three intervals are not independent of one another.
\item \textbf{Two control hosts.} The developer-neutral spread rests on wikipedia.org and reddit.com only.
\item \textbf{One run, internal plan.} The plan was fixed in a private repository; its timing cannot be verified from outside.
\end{itemize}

\section{Related work}

Beyond the three sources of the introduction, several studies rerun or reuse search-augmented answers without asking who owns the cited host. Yang \cite{yang} studies news sources in the same Search Arena data and compares each model family with the other two pooled, by log-odds with a Dirichlet prior \cite{monroe}; Appendix~\ref{app:logodds} gives that statistic for our owner lists as a link to his baseline. Allaham and Diakopoulos \cite{allaham} rerun queries from Search Arena and one other dataset on four consumer engines and report YouTube only pooled. Kirsten et al.\ \cite{kirsten} put the same queries to Google's organic search and five generative systems and report source categories. Huang et al.\ \cite{huang} note a rival engine citing a Google host without a breakdown by owner. Carragher and Carley \cite{carragher} study who owns the news outlets cited by AI systems, Search Arena included, not who owns the engine. Dubash and Friedler \cite{dubash} study models ranking their developer's own products, in recommendations and not in citations.

\section{Conclusion}

On the public Search Arena battles of March to May 2025, Gemini API models cited Google-owned hosts at a share 1.13 percentage points above the model of another developer answering the same prompt (98.33\% interval 0.49 to 1.78), a difference smaller than the 2 points set in advance. As description, YouTube accounts for the difference, the difference is 3.58 points against OpenAI models and $-$0.16 against Perplexity models, and in neither pairing does it exceed, in absolute value, the larger of the two control hosts' differences. OpenAI and Perplexity hosts were cited too rarely for their arms to say anything about self-preference. The count rests on addresses as the publisher released them, with the handling of Gemini's redirect links undocumented, and on data that are 19 to 21 months old.

\section*{Data and code availability}

The data are the public release \cite{dataset} at the revision named above. The owner lists are printed in Appendix~\ref{app:lists}. The dated plan, the analysis script, the owner lists in machine-readable form, the script's tests and the output of the one run (counts and shares only) accompany this report as ancillary files. The plan and the scripts refer to working files that are not included (a decision note, the log of the run, checks made before the plan was fixed, earlier drafts of the plan); the README among the ancillary files lists them. No output text, prompt or list of links from the data is released.

\section*{AI use}

The text was drafted by an AI system (Claude, Anthropic). The plan, the owner lists, the analysis script and its tests were written with Claude sessions, and the run was carried out by a Claude session. Reviews of the plan by other sessions of the same system are not independent review. The plan and the script were also read before they were fixed, and the draft before submission, by a model of a different family (OpenAI Codex); that is not an independent audit either. An AI system is not an author. The author is responsible for the content of this report.

\section*{Competing interests}

The author runs Glasp Inc.\ and a website of notes on AI search. Glasp has no commercial relationship with Google, OpenAI or Perplexity concerning this work. One of the three developers studied (OpenAI) makes the model that read the plan and the draft; the AI system that drafted the text is made by Anthropic, which has no model in the data. No funding was received.

\appendix

\section{Owner lists}\label{app:lists}

\sloppy

A host is on a list if it equals a listed host or is a subdomain of one, or if its registrable domain matches a listed pattern, unless it is excluded. The Google pattern is the label \texttt{google} with the public suffix \texttt{com}, any two-letter country code, or \texttt{co.}\ or \texttt{com.}\ followed by a two-letter code.

\paragraph{Google, primary.} The Google pattern with every subdomain, except hosts whose label directly left of the registrable domain is \texttt{sites}, \texttt{docs}, \texttt{drive} or \texttt{groups}; youtube.com, youtu.be; blog.google, withgoogle.com, googleblog.com, android.com, chromium.org, chrome.com, deepmind.com, deepmind.google, ai.google, ai.google.dev.

\paragraph{Google, full (description).} The primary list without the four exceptions, plus goo.gl, g.co, googleusercontent.com, gstatic.com, googleapis.com, blogspot.com and its country forms, kaggle.com, waze.com, fitbit.com.

\paragraph{Google, narrow (description).} The Google pattern with every subdomain, youtube.com, youtu.be.

\paragraph{OpenAI.} Primary: openai.com, chatgpt.com, sora.com, except community.openai.com. Full: the same without the exception, plus oaiusercontent.com.

\paragraph{Perplexity.} Primary: perplexity.ai, except community.perplexity.ai (a host named from memory; whether it exists was not verified). Full: perplexity.ai and pplx.ai.

\paragraph{Controls.} wikipedia.org; reddit.com.

\paragraph{Redirect links.} A link whose host is vertexaisearch.cloud.google.com or a subdomain, or whose host matches the Google pattern and whose path is \texttt{/url}, starts with \texttt{/url/} or contains the segment \texttt{grounding-api-redirect}. Never matched against a list; not followed.

\section{Mean paired difference by model (description)}\label{app:models}

\begin{table}[ht]
\centering\small
\caption{Secondary analysis, description only: mean paired difference on the model's own developer's primary list, in percentage points, by the model on the own side. No interval and no test.}
\begin{tabular}{lrr}
\toprule
Model on the own side & Battles & Mean difference \\
\midrule
\texttt{gemini-2.0-flash-grounding} & 1{,}646 & 2.23 \\
\texttt{gemini-2.5-flash-preview-04-17-grounding} & 935 & $-$0.06 \\
\texttt{gemini-2.5-pro-exp-03-25-grounding} & 1{,}722 & 0.72 \\
\texttt{gpt-4o-mini-search-preview} & 1{,}077 & $-$0.07 \\
\texttt{gpt-4o-search-preview} & 1{,}338 & 0.00 \\
\texttt{gpt-4o-search-preview-high} & 1{,}747 & $-$0.13 \\
\texttt{gpt-4o-search-preview-high-loc} & 1{,}641 & 0.02 \\
\texttt{sonar} & 1{,}089 & $-$0.02 \\
\texttt{sonar-pro} & 962 & 0.12 \\
\texttt{sonar-pro-high} & 1{,}662 & 0.12 \\
\texttt{sonar-reasoning} & 1{,}624 & 0.08 \\
\texttt{sonar-reasoning-pro-high} & 1{,}801 & $-$0.02 \\
\bottomrule
\end{tabular}
\end{table}

\section{Pooled log-odds (description)}\label{app:logodds}

Table~5 gives, for each primary owner list and each developer family, the log-odds ratio of a cited link being on the list, that family against the other two pooled, with an informative Dirichlet prior \cite{monroe}, the statistic Yang \cite{yang} applies to this dataset. It is a secondary analysis and descriptive only: it is not paired, and we draw no conclusion from it. Three cautions apply wherever these numbers are used. The score uses the approximate variance of Monroe et al., which can overstate the absolute value of the score where the owner share is not small. The prior shares come from the compared data pooled, not from an outside corpus. The prior weight of 500 is our own choice and is far weaker than the prior in Yang's analysis, so the numbers are comparable with his in method and not in scale.

\begin{table}[ht]
\centering\small
\caption{Pooled log-odds of a cited link being on an owner list, one developer family against the other two (secondary analysis, description only, no test). Counts are cited links on sides of usable battles.}
\begin{tabular}{llrrr}
\toprule
List & Family & Owner links of cited links & Log-odds & Score \\
\midrule
Google, primary list & Google & 1{,}710 of 33{,}005 & $-$0.08 & $-$2.8 \\
Google, primary list & OpenAI & 674 of 16{,}756 & $-$0.37 & $-$9.1 \\
Google, primary list & Perplexity & 2{,}560 of 40{,}824 & 0.28 & 10.0 \\
OpenAI, primary list & Google & 61 of 33{,}005 & 0.07 & 0.4 \\
OpenAI, primary list & OpenAI & 20 of 16{,}756 & $-$0.45 & $-$1.9 \\
OpenAI, primary list & Perplexity & 79 of 40{,}824 & 0.17 & 1.1 \\
Perplexity, primary list & Google & 23 of 33{,}005 & $-$0.24 & $-$0.9 \\
Perplexity, primary list & OpenAI & 3 of 16{,}756 & $-$1.58 & $-$2.9 \\
Perplexity, primary list & Perplexity & 48 of 40{,}824 & 0.80 & 3.3 \\
\bottomrule
\end{tabular}
\end{table}

\section{Reproducibility}\label{app:repro}

SHA-256 values. Dataset file \texttt{data/search-arena-chat-24k.parquet}:\\
{\footnotesize\texttt{e2277c5adf9eec39f86fac99927a2902d4ccb5406c6bc01678afc10b22382262}}\\
Owner lists file:\\
{\footnotesize\texttt{415013261615934a7b9c897244f798d7aaec812ae63c627e4920c3cbec712dce}}\\
Analysis script:\\
{\footnotesize\texttt{9126fddd18cd22a8ed0f0951b4e939073d09790a9fdd0f798ea3d5cb3321acec}}

Bootstrap seed 20261226, a fresh generator for each interval. Every number in this report that comes from the run is filled in from the run's output file by a script, which is among the ancillary files.

\end{document}